\newif\ifrevtex
\IfFileExists{revtex4-2.cls}{\revtextrue}{\revtexfalse}
\ifrevtex
\documentclass[aps,prl,twocolumn,superscriptaddress,nofootinbib]{revtex4-2}
\else
\documentclass[10pt,twocolumn]{article}
\usepackage[margin=0.75in,columnsep=0.25in]{geometry}
\newcommand{\affiliation}[1]{}
\newcommand{\email}[1]{}
\fi
\usepackage{amsmath,amssymb,graphicx}
\usepackage[colorlinks=true,linkcolor=blue!50!black,citecolor=blue!50!black,urlcolor=blue!50!black]{hyperref}
\usepackage{xcolor}

\newcommand{\cS}{\mathcal S}
\newcommand{\cW}{\mathcal W}

\newcommand{\Res}{\operatorname*{Res}}

\newcommand{\thetitle}{Constructive Resurgence in Multi-well Systems: All Nonperturbative Physics from Perturbation Theory}
\newcommand{\abstracttext}{%
We show that for a multiwell quantum potential with $N$ different harmonic vacua, all nonperturbative effects can be decoded from perturbation theory by a simple and constructive algebraic procedure.
Pairing $\hbar$ with the energy and the moduli parameters associated with the locations of the vacua
gives $N-1$ quantum Riemann bilinear identities. These identities imply that even though the actions
of wells and barriers are quantum corrected at each perturbative order, their symplectic form is not. This fact enables an algebraic algorithm to generate all nonperturbative data.}

\begin{document}
\date{\today}

\title{\thetitle}
\author{Gerald V. Dunne}
\email{gerald.dunne@uconn.edu}
\affiliation{Department of Physics, University of Connecticut, Storrs, CT 06269-3046, USA}
\author{Mustafa T\"ure}
\email{mture@ncsu.edu}
\affiliation{Department of Physics and Astronomy, North Carolina State University, Raleigh, NC 27607, USA}
\author{Mithat \"Unsal}
\email{unsal.mithat@gmail.com}
\affiliation{Department of Physics and Astronomy, North Carolina State University, Raleigh, NC 27607, USA}

\ifrevtex
\begin{abstract}\abstracttext\end{abstract}
\maketitle
\else
\twocolumn[{\begin{center}{\Large\bfseries \thetitle\par}\vspace{6pt}
Mustafa T\"ure$^{1}$, Mithat \"Unsal$^{1}$ and Gerald V. Dunne$^{2}$\\[2pt]
{\small\itshape $^{1}$Department of Physics and Astronomy, North Carolina State University, Raleigh, NC 27607, USA\\
$^{2}$Department of Physics, University of Connecticut, Storrs, CT 06269-3046, USA}\end{center}
\begin{quote}\small\abstracttext\end{quote}\vspace{8pt}}]
\fi

Tunneling between several degenerate minima, and the instantons that describe it, play a prominent role across
physics: in quantum chemistry~\cite{Connor:1969,Miller:1975,Zhu:2023water,lawrence2025unified}, in condensed
matter~\cite{vanderWiel:2002,Johnstone:2025,Fefferman:2025pnas,Fefferman:2025excited},  in AMO physics~\cite{Hoe:1982,Damburg:1984}, in material science~\cite{Grahn:1995,Tsu:2007,Yamauchi:2026} and in quantum field
theory~\cite{Unsal:2007jx,Marino:2012zq,Dunne:2012ae,Marino:2023epd}. It is therefore important to be able to compute the
fluctuations around instantons efficiently. Perturbation theory around each vacuum and the fluctuations around each
instanton~\cite{Vainshtein:1981wh,Coleman:1985} are usually regarded as independent information and are computed
separately. Even in quantum mechanics, computing high-order fluctuations about instantons is challenging, using exact
quantization conditions~\cite{ZinnJustin:2004ib,ZinnJustin:2004II,Mironov:2009uv}, with Feynman
diagrams~\cite{Escobar-Ruiz:2015nsa,Escobar-Ruiz:2015rfa,Dersy:2026beyond,Dersy:2026doubly}, and in quantum
chemistry~\cite{Lawrence:2023pc}. With several species of
instantons, even the leading order requires care. Remarkable exceptions
are known for potentials with genus 1 spectral curves, such as the double well, the cubic potential,
the sine-Gordon potential and the symmetric triple well~\cite{Alvarez:2000,Alvarez:2002,Alvarez:2004,Lukyanov:2011wd,Dunne:2013ada,Dunne:2014bca}. There, the perturbative energy
$E(B,\hbar)$, as a function of the quantum number $B=n+\frac12$ and of $\hbar$, determines the instanton fluctuation
function for all levels through a simple explicit formula: $E$ through order $\hbar^M$ gives the fluctuations through order
$\hbar^{M-1}$. We call this \emph{constructive resurgence}, a low-order/low-order (or perturbative/nonperturbative, P/NP)
relation. It is much stronger than the generic high-order/low-order resurgence relations: the ambiguity of the Borel-resummed
perturbation series is cancelled by that of the instanton--anti-instanton
amplitude~\cite{Ecalle:1981,Damburg:1984,Brezin:1977gk,Bogomolny:1980ur,ZinnJustin:1981dx,ZinnJustin:2004ib,Marino:2012zq,Dunne:2016nmc,Aniceto:2018bis}, so that the path integral, summed over a complete basis of saddles,
is well defined and the sectors are tied by consistency conditions. These conditions, however, do not give a practical way to
compute systematically the fluctuations around the instantons, the higher terms in the transseries.

Constructive resurgence extends to other potentials of genus one, manifestly or
secretly~\cite{Krefl:2013bsa,Gorsky:2014lia,Hatsuda:2016mdw,Duan:2018dvj,Dunne:2016Mathieu,Kozcaz:2016cheshire,Gahramanov:2015yxk,Cavusoglu:2023bai,Cavusoglu:2024usn}, and its origin is geometric~\cite{Basar:2017hpr,Codesido:2017dns,Codesido:2017strings,Meynig:2025lnk}: the perturbative and the instanton data are quantum periods of the complex algebraic curve
$p^2=2(u-V)$, and their symplectic pairing receives no quantum corrections. In mathematical language, this is a \emph{single} quantum Riemann bilinear identity, a quantum Wronskian
condition~\cite{Basar:2017hpr}. Similar structures are known
for topological strings and  topological recursion~\cite{Nekrasov:2009rc,Mironov:2009uv,Aganagic:2011mi,Eynard:2007}.

Quantum periods and exact quantization conditions at higher genus have been studied extensively~\cite{Grassi:2018spf,Kreshchuk:2018qyp,Ito:2018eon,Grassi:2019,Misumi:2024gtf,Behtash:2026,Kozcaz:2026},
but despite much effort the fundamental question has remained open. In simple terms, it is this:
\emph{in a potential with $N$ degenerate harmonic minima, perturbation theory around each minimum is known from the
Bender--Wu recursion~\cite{Bender:1969si,Bender:1973rz,Sulejmanpasic:2016fwr}  or from an all-orders Bohr-Sommerfeld condition}; does this perturbative data determine the fluctuations around all the $N-1$ instanton sectors, constructively
and simply? In this work we show that it does.


The choice of potential is deliberate, since it represents the full-rank case. A polynomial potential of degree $2N$
defines a curve of genus $g=N-1$, and the number of P/NP relations equals the number of instantons that contribute to
the spectrum, at most one per barrier. The anharmonic oscillators of~\cite{TU} have a single relation, as the double
well does, although their other cycles also enter it. With $N$ degenerate minima all $N-1$ instantons contribute, and
all $N-1$ relations are needed; these are the relations we construct. Potentials with fewer real minima lie in
between~\cite{TU,Cavusoglu:2026}; related higher-genus P/NP relations were studied in~\cite{Kaya:2026,Gahramanov:2026hld,Gahramanov:2026yby}.

The main idea is to treat the positions of the vacua as symbols (moduli of the spectral curve). At genus one, the identity pairs
$\hbar$ with the energy, and one relation fixes the one instanton function. With $N-1$ instantons one relation is not
enough. But perturbation theory with symbolic vacua also tells us how the well actions change as the vacua move.
Pairing $\hbar$ with the energy and with the $N-2$ independent motions of the vacua yields $N-1$ relations, the number of distinct instantons. These relations are linear in the instanton data, so the construction is algebraic and simple. Written at
fixed quantum numbers, they take the form of the double-well relation, once for each barrier.
An important feature of these quantum Riemann bilinear identities is that the actions of the wells and of the
barriers, quantum periods of one curve of genus $N-1$, are corrected at every order in $\hbar$, but the symplectic
form they define, as a function of $\hbar$, of the energy and of the positions of the vacua, is not. A cancellation
of this kind was observed in a related setting~\cite{Kozcaz:2026} and shown for pairings along deformations that keep the
residues fixed~\cite{Kaya:2026,Cavusoglu:2026}. Since the exact quantization conditions
are functions of the quantum periods~\cite{Voros:1983,Delabaere:1993,Delabaere:1997,Ture:2024qhj,Sueishi:2020,Gu:2022}, the complete transseries of every
level~\cite{ZinnJustin:2004ib,Dunne:2020gtk,vanSpaendonck:2023} is fixed by perturbation theory around the vacua and by classical data: resurgence becomes
constructive. It is also local: in the Borel plane, a well sees only the bions of its own barriers.
Derivations are collected in the End Matter, and proofs and further examples are in~\cite{TU2}.

\subsection{Quantum periods}
\begin{figure}[t]
\includegraphics[width=\columnwidth]{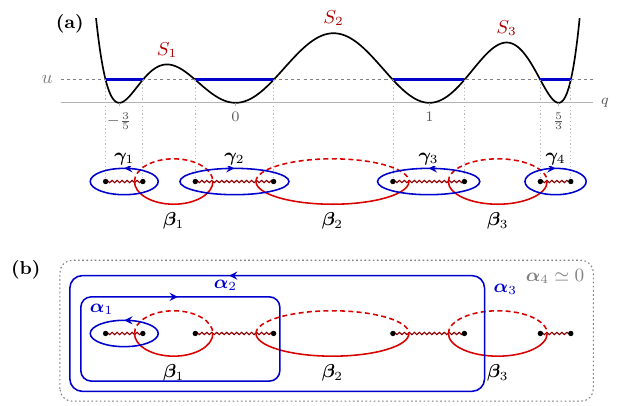}
\caption{The four-well potential $V=\frac12(q+\frac35)^2q^2(q-1)^2(q-\frac53)^2$ and its cycles, drawn as
in~\cite{TU2}.  This potential has been chosen to have distinct harmonic minima, and with barriers that are different but not so different that subleading nonperturbative effects cannot be detected (see Fig. \ref{fig:borel}). (a) At an energy $u$ below the barrier tops, the classically allowed intervals (blue) are the branch cuts of
$p^2=2u-\cW'^2$, between pairs of turning points. The well cycles $\gamma_j$ (blue) encircle the
cuts, and the barrier cycles $\beta_k$ (red), which carry the bion actions $S_k$, run between neighboring cuts; dashed
segments lie on the second sheet. Arrows give the orientations for which all $B_j>0$; they alternate along the chain.
(b) The cycle $\alpha_k=\gamma_k-\gamma_{k-1}+\dots\pm\gamma_1$ dual to $\beta_k$, Eq.~\eqref{eq:basis}, is a single
contour enclosing the first $k$ cuts. Each $\beta_k$ crosses $\alpha_k$ once on the first sheet and lies inside $\alpha_l$
for $l>k$ and outside it for $l<k$. The contour around all cuts encloses only infinity and is trivial: this is the sum
rule $\sum_j(-1)^jB_j=0$. Every cycle of the basis is physical.}
\label{fig:curve}
\end{figure}

Consider the Schr\"odinger equation $-\frac{1}{2} \psi^{\prime\prime} +V \psi=E\, \psi$, with potential
\begin{equation}
V(q)=\tfrac12\cW'(q)^2,\qquad \cW'(q)=\prod_{j=1}^N(q-q_j),
\label{eq:V}
\end{equation}
with $q_1<\dots<q_N$, well frequencies $\omega_j=|\cW''(q_j)|$, and bion actions $S_k=2|\cW(q_{k+1})-\cW(q_k)|$ for the
$N-1$ barriers~\cite{Dunne:2020gtk} (Fig.~\ref{fig:curve}). The spectral curve $p^2=2u-\cW'(q)^2$ has genus $g=N-1$, where $u=\hbar E$. Below the lowest
barrier top, its $N$ allowed intervals define well cycles $\gamma_j$, and its $N-1$ forbidden intervals barrier cycles
$\beta_k$. With $\psi=e^{\frac i\hbar\int p_Q\,dq}$ the Riccati equation is solved by a series in $\hbar$, and every cycle
carries a quantum period $W_\gamma(u,\hbar)=\frac1\hbar\sum_\ell\hbar^{2\ell}D_{2\ell}W^{(0)}_\gamma(u)$, with the same differential
operators $D_{2\ell}$ for all cycles~\cite{Voros:1983,Delabaere:1993,Ture:2024qhj,Dunham:1932}.

Every cycle of this curve is physical. Barrier $\beta_k$ meets only its two neighboring wells, so the cycle dual to it
is the alternating sum of the wells on its left (Fig.~\ref{fig:curve}b),
\begin{equation}
\alpha_k=\sum_{j\le k}(-1)^{k-j}\gamma_j,\qquad a_k=W_{\alpha_k},\qquad a^D_k=W_{\beta_k},
\label{eq:basis}
\end{equation}
and $(\alpha_k,\beta_k)_{k=1}^g$ is a symplectic basis made of physical cycles only. The quantum number of well $j$ is
$B_j=a_{j-1}+a_j$ ($a_0=a_N=0$). Perturbation theory in well $j$ is the quantization $B_j=n+\frac12$, solved by the
perturbative ladder $u=\hbar E_j(B,\hbar)$. The barrier periods carry the instantons. At $u\to0$ every well cycle
vanishes, and a barrier period carries the logarithms of its two neighboring wells. Separating them,
\begin{equation}
\begin{aligned}
e^{-a^D_k}=2\pi\,e^{-A_k}&\prod_{j=k,k+1}\frac{(2\omega_j\Delta_k^2/\hbar)^{B_j}}{\Gamma(\frac12+B_j)}\\
\times&\prod_{j\neq k,k+1}\left|\frac{q_{k+1}-q_j}{q_k-q_j}\right|^{2(-1)^{j-k}B_j},
\end{aligned}
\label{eq:weber}
\end{equation}
with $\Delta_k=q_{k+1}-q_k$, defines the instanton fluctuation function $A_k$. A barrier thus carries a Weber factor, with the
quantum number of the well taken off-shell, for each of its two wells, and a cross-ratio of the vacua for each far well.
This extends the Weber-function matching at the bottom of a single well~\cite{Ford:1959,ZinnJustin:2004ib,Dunne:2014bca,Takei:2008}, and it holds for every
$N$~\cite{TU2}. 
In the
energy variable $E=u/\hbar$, $A_k=S_k/\hbar+\sum_{m\ge1}\hbar^mA_{k,m}(E)$ with polynomials $A_{k,m}$ of degree
$\le m+1$. The perturbative data are the $g$ independent ladders; the non-perturbative data are the $g$ functions $A_k$.
 For generic vacua the levels of different wells are not degenerate, and the first non-perturbative effect
in each well is a bion, $e^{-a^D_k}\propto e^{-S_k/\hbar}$: the relations below connect vacua and bions. When a symmetry
makes wells equivalent, instantons, $e^{-a^D_k/2}$, split their degenerate levels, and the same $A_k$ connect
instantons, bions and vacua.

\subsection{The symplectic form is classical}
Our main result is that the symplectic pairing of the quantum periods
receives no quantum corrections, to all orders in $\hbar$ and for every $N$. This is despite the fact that each individual action and dual action does receive quantum corrections at each perturbative order. At fixed vacua it reads
\begin{equation}
\sum_{k=1}^{N-1}\{a_k,a^D_k\}=\frac{\cS}{\hbar^3},\qquad\{f,h\}=\partial_\hbar f\,\partial_uh-\partial_\hbar h\,\partial_uf,
\label{eq:RBI}
\end{equation}
where
\begin{equation}
\begin{aligned}
\cS&=\sum_{k=1}^{N-1}\frac{S_k}{\Omega_k}=\frac{2\sum_{j<j'}(q_j-q_{j'})^2}{(N-1)N(N+1)},\\
\frac1{\Omega_k}&=\Big|\sum_{j\le k}\frac{(-1)^j}{\omega_j}\Big|.
\end{aligned}
\label{eq:S}
\end{equation}
$\cS=2\Res_\infty \cW\,dq/\cW'$ is a residue at infinity. It is built from the instanton actions and from effective
frequencies $\Omega_k$ of the wells on one side of each barrier, so it is fixed by complexified classical mechanics. For
$N=2$ ($\cS=\frac13$) Eq.~\eqref{eq:RBI} is the double-well relation of~\cite{Alvarez:2002,Alvarez:2004,Basar:2017hpr,Codesido:2017dns}. Inserting~\eqref{eq:weber},
all Gamma functions drop out, for every $N$:
\begin{equation}
\sum_{k=1}^{N-1}\{a_k,A_k\}=\frac{\cS}{\hbar^3}+\frac1{2\hbar}\,\partial_u\sum_{j=1}^NB_j^2 .
\label{eq:RBIA}
\end{equation}
This is one relation between the $g=N-1$ unknown functions $A_k$ and the perturbative data. The others appear when the
vacua move: the pairings of $\hbar$ with the motions of the vacua are classical as well.

\subsection{Instantons from linear algebra}
We write all relations at fixed $E=u/\hbar$. Eq.~\eqref{eq:RBI}, and
the pairings of the $g-1$ shape directions $\partial_{q_j}$ with $\partial_\hbar|_E$, read
\begin{equation}
\boxed{\begin{aligned}
\sum_k\big(\partial_\hbar a_k\,\partial_Ea^D_k-\partial_\hbar a^D_k\,\partial_Ea_k\big)&=\frac{\cS}{\hbar^2},\\
\sum_k\big(\partial_{q_j}a_k\,\partial_\hbar a^D_k-\partial_{q_j}a^D_k\,\partial_\hbar a_k\big)&=\frac{(N-1)E}{2\hbar^2}\,
\partial_{q_j}\cS,
\end{aligned}}
\label{eq:hE}
\end{equation}
with classical right-hand sides. Here $j$ runs over $N-2$ of the independent vacuum moduli, the other two being held fixed, since
translations and dilations give nothing new. Therefore, there are exactly $g$ relations for $g$ unknowns. Each line is a
Riemann bilinear identity for a pair of deformations of the curve, with quantum periods on the left and a classical
residue at infinity on the right. These are the quantum Riemann bilinear identities; for $N=2$ only the first line
exists. They can be solved order
by order in $\hbar$. We count orders by the power of $\hbar$ in the fluctuation functions,
$A_k=\sum_{m\ge-1}\hbar^mA_{k,m}(E)$, with $A_{k,-1}=S_k$ and $A_{k,0}$ the classical $O(u)$ term of the barrier
action. Since $a_k=E/\Omega_k+O(\hbar)$, the coefficient $A_{k,m}$ first appears at order $\hbar^{m-1}$, and only
algebraically, through the frequencies:
\begin{equation}
\begin{aligned}
-m\sum_k\frac{A_{k,m}}{\Omega_k}&=R^{(m)}_0,\\
mE\sum_k\partial_{q_j}\Big(\frac1{\Omega_k}\Big)A_{k,m}&=R^{(m)}_j .
\end{aligned}
\label{eq:linear}
\end{equation}
The right-hand sides contain only perturbative data and lower orders. The matrix on the left is the
same at every order, and it is invertible when the frequency vectors $1/\Omega_k$ and their shape derivatives are
independent. At $m=-1$, with $A_{k,-1}=S_k$, the relations read
\begin{equation}
\sum_k\frac{S_k}{\Omega_k}=\cS,\qquad\sum_k\partial_{q_j}\Big(\frac1{\Omega_k}\Big)S_k=-\frac{N-1}2\,\partial_{q_j}\cS,
\label{eq:actions}
\end{equation}
so the instanton actions follow from the frequencies of the wells. At $m=0$ the factor $m$ vanishes, and the $\hbar^0$
term of $A_k$ is the classical barrier action at $O(u)$; in the normalization~\eqref{eq:weber} it is zero. For $m\ge1$
every $A_{k,m}$ follows, and no free constant remains.

This is our main conclusion. The perturbative expansions around the $N$ vacua, followed as the vacua move, determine all
instanton actions and all instanton fluctuation functions. The only classical input is the positions of the vacua. In
practice the entire quantum input is perturbation theory in each harmonic minimum of the potential. This can be computed by the all-orders Bohr-Sommerfeld approach~\cite{ZinnJustin:2004ib,ZinnJustin:2004II} or the Bender--Wu recursion~\cite{Bender:1969si,Sulejmanpasic:2016fwr} around each minimum, with the positions of
the vacua kept as symbols, and each order costs one linear solve.

\subsection{One double-well relation per barrier}
For the double well, constructive resurgence is the relation
$\partial E/\partial B=-(\hbar/S)(2B+\hbar\,\partial_\hbar A)$~\cite{Alvarez:2002,Alvarez:2004,Dunne:2013ada,Dunne:2014bca}. With $N$ wells there
is one independent quantum number per barrier, $a_k$, but at a fixed potential all of them are functions of one energy,
and $\partial E/\partial a_k$ makes no sense. Moving the vacua makes them independent: the energy and the $N-2$ shape
parameters are $g=N-1$ variables. The \emph{multi-ladder} $E(a_1,\dots,a_g;\hbar)$ is the energy at which the wells have
prescribed quantum numbers $B_j=a_{j-1}+a_j$, with $\cS$ and the center of mass held fixed; it is perturbation theory
around all the wells, inverted jointly. Written at fixed quantum numbers, the identities take the double-well form,
barrier by barrier:
\begin{equation}
\boxed{\;\frac{\partial E}{\partial a_k}=-\frac{\hbar}{\cS}\Big(B_k+B_{k+1}+\hbar\,\frac{\partial\mathcal A_k}{\partial\hbar}\Big)\;}
\label{eq:DUbarrier}
\end{equation}
Here $\mathcal A_k$ is $A_k$ with the classical logarithms of~\eqref{eq:weber}, which move with the vacua, absorbed.
The constant is the same $\cS$ for every barrier ($\cS=S$ for $N=2$), and the $2B$ of the double well
becomes $B_k+B_{k+1}$: a barrier sees the quantum numbers of the two wells it connects. Order by order, with
$E=\sum_m\hbar^mE^{(m)}$, $\mathcal A_{k,m}=-(\cS/m)\,\partial E^{(m+1)}/\partial a_k$ for $m\neq0$: as for the double well, order $\hbar^{m+1}$ of
perturbation theory gives order $\hbar^m$ around every instanton, and the instanton actions are the gradient of the
harmonic multi-ladder, $S_k=\cS\,\partial E^{(0)}/\partial a_k$.

\subsection{Example: four wells}
Consider $\cW'=(q+\frac35)\,q\,(q-1)(q-\frac53)$ to illustrate the procedure, (Fig.~\ref{fig:curve}). Its wells have frequencies
$\omega_j=(\frac{272}{125},1,\frac{16}{15},\frac{68}{27})$, and the inner barrier pairs with a genuine combination of
wells, $\alpha_2=\gamma_2-\gamma_1$. The perturbative input is the four ladders, followed as $q_1$ and $q_4$ move,
\begin{equation}
\begin{aligned}
E_1&=\tfrac{272}{125}B-\hbar\big(\tfrac{730675}{665856}+\tfrac{1072375}{55488}B^2\big)\\
&\quad-\hbar^2\big(\tfrac{1294709017578125}{30148766466048}B+\tfrac{91850704296875}{443364212736}B^3\big)-\dots,\\
E_2&=B-\hbar\big(\tfrac{1397}{1800}+\tfrac{467}{150}B^2\big)\\
&\quad-\hbar^2\big(\tfrac{2411989}{202500}B+\tfrac{1430719}{101250}B^3\big)-\dots,\\
E_3&=\tfrac{16}{15}B-\hbar\big(\tfrac{175}{256}+\tfrac{177}{64}B^2\big)\\
&\quad-\hbar^2\big(\tfrac{1955475}{262144}B+\tfrac{557805}{65536}B^3\big)-\dots,\\
E_4&=\tfrac{68}{27}B-\hbar\big(\tfrac{214893}{231200}+\tfrac{961389}{57800}B^2\big)\\
&\quad-\hbar^2\big(\tfrac{12043079707671}{454354240000}B+\tfrac{433948325697}{3340840000}B^3\big)-\dots .
\end{aligned}
\label{eq:ladders}
\end{equation}
This perturbative data can be computed straightforwardly for each well by inverting an all-orders Bohr-Sommerfeld condition~\cite{ZinnJustin:2004ib,ZinnJustin:2004II,Marino:2021} or using the Bender-Wu recursion~\cite{Bender:1969si,Bender:1973rz,Sulejmanpasic:2016fwr}.
With $\Omega_k=(\frac{272}{125},\frac{272}{147},\frac{68}{27})$ and $\cS=\frac{307}{750}$, the three
relations~\eqref{eq:actions} read
\begin{equation}
\begin{pmatrix}\frac{125}{272}&\frac{147}{272}&\frac{27}{68}\\[2pt]
\frac{139375}{110976}&\frac{15195}{36992}&\frac{405}{2312}\\[2pt]
-\frac{1875}{9248}&-\frac{18369}{46240}&-\frac{1458}{1445}\end{pmatrix}
\begin{pmatrix}S_1\\[2pt] S_2\\[2pt] S_3\end{pmatrix}=
\begin{pmatrix}\frac{307}{750}\\[2pt]\frac{67}{150}\\[2pt]-\frac{23}{50}\end{pmatrix},
\label{eq:matrix}
\end{equation}
with solution $S_k=(\frac{5793}{31250},\frac{37}{90},\frac{104}{405})$, which are the bion actions of the three barriers. These agree with the conventional method, integrating $2\mathcal W^\prime$ between minima \cite{Coleman:1985}, but here they were derived by simple algebra. The
same matrix, at each higher order, generates the fluctuation functions for each of the 3 nonperturbative functions $A_k$:
\begin{equation}
\begin{aligned}
A_1&=\tfrac{5793}{31250\hbar}+\hbar\big(\tfrac{81918459193}{27166924800}+\tfrac{102305858145283}{9852538060800}E^2\big)+\dots,\\
A_2&=\tfrac{37}{90\hbar}+\hbar\big(\tfrac{4307339599}{1598054400}+\tfrac{86418157304813}{9852538060800}E^2\big)+\dots,\\
A_3&=\tfrac{104}{405\hbar}+\hbar\big(\tfrac{6685208663}{3018547200}+\tfrac{6385504630453}{1094726451200}E^2\big)+\dots
\end{aligned}
\label{eq:Ak}
\end{equation}
All coefficients are rational, there is no $\hbar^0$ term, and $A_{k,m}$ has parity $(-1)^{m+1}$. No information about
the barriers entered beyond the positions of the vacua.

\subsection{Which bions does a well see?}
\begin{figure}[t]
\includegraphics[width=\columnwidth]{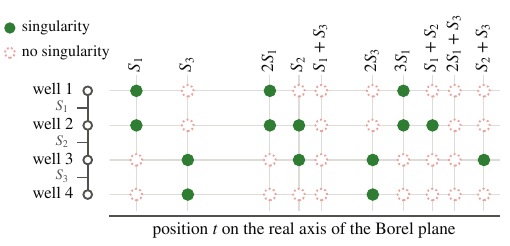}
\caption{What each well sees. Candidate singularities of the Borel transform of the ground-state series of each
well, at $t=\sum_k\nu_kS_k$ with integers $\nu_k\ge0$, for the potential of Fig.~\ref{fig:curve}. The wells are the rows; the barriers, with their bion
actions, are the links between them. A well sees the bions of the barriers that bound it, and no others.}
\label{fig:borel}
\end{figure}

Equation~\eqref{eq:DUbarrier} is local: a barrier sees only the two wells it connects. The Borel plane is local for the
same reason, the intersection pairing of the cycles. Two cycles intersect only if their intervals share a turning point,
so $\gamma_j\cdot\beta_k=\delta_{jk}+\delta_{j-1,k}$ and $\beta_k\cdot\beta_l=0$. This pairing defines the left-hand
side of Eq.~\eqref{eq:RBI}, and it is the exponent in the Delabaere--Dillinger--Pham formula for the Stokes automorphism
of the periods~\cite{Delabaere:1993,Delabaere:1997}. In the basis~\eqref{eq:basis} it acts barrier by barrier,
\begin{equation}
e^{2\pi ia_k}\to e^{2\pi ia_k}\big(1+e^{-a^D_k}\big),\qquad a^D_k\to a^D_k .
\label{eq:stokes}
\end{equation}
Since $B_j=a_{j-1}+a_j$, the ladder of well $j$ jumps only through its own two barriers. So its Borel transform is singular only at integer combinations of $S_{j-1}$ and $S_j$, however small the action of a
barrier further away~\cite{TU2} (Fig.~\ref{fig:borel}); a far barrier enters the levels of the well only through real,
unambiguous terms. The leading jump, $e^{-a^D_k}/2\pi i$, at the weaker of the two barriers, carries
$\hbar^{-(B_k+B_{k+1})}$ by Eq.~\eqref{eq:weber}, so the leading singularity is
\begin{equation}
\Big(1-\frac t{S_k}\Big)^{-(B_k+B_{k+1})},
\label{eq:borelsing}
\end{equation}
with $B_k+B_{k+1}=\omega_jB\,(1/\omega_k+1/\omega_{k+1})$, the combination of Eq.~\eqref{eq:DUbarrier} at the energy
$\omega_jB$ of the level. This structure is illustrated in Fig. \ref{fig:borel}, which shows the Borel singularities revealed by a Pad\'e-Conformal analysis of the Borel plane for the perturbative series of the ground-state energy of each of the 4 wells.
 To first order, Eq.~\eqref{eq:stokes} gives
$\operatorname{Im}E_{j,\pm}=\mp\frac1{4\pi}\frac{\partial E_j}{\partial B}\,e^{-a^D_k}$, so the fluctuations around the
bion fix the large-order growth of each series with all its corrections. The resurgent cancellation therefore holds
order by order, as for the double well~\cite{Bogomolny:1980ur,ZinnJustin:1981dx,Dunne:2013ada,Dunne:2014bca}.

\subsection{Why there are no quantum corrections}
The identities~\eqref{eq:RBI} and~\eqref{eq:hE} are components of a single statement. As functions of $\hbar$, $u$ and
the positions of the vacua, the quantum periods define a symplectic form that is, to all orders in $\hbar$ and for every
$N$,
\begin{equation}
\boxed{\;\sum_{k=1}^{N-1}d a_k\wedge d a^D_k=\frac1{2\hbar^3}\,\iota_{\hat s}\big(d\hbar\wedge d u\wedge d\cS\big)\;}
\label{eq:compact}
\end{equation}
Here $\hat s=(N+1)\hbar\,\partial_\hbar+2Nu\,\partial_u+2\cS\,\partial_\cS$ generates the dilations $q\to\lambda q$, and the
interior product $\iota_{\hat s}$ fills one of the three slots of the volume element with $\hat s$.
Each area is corrected at every order; their sum is not. The vacua enter only through $\cS$. The $(\hbar,u)$ component is Eq.~\eqref{eq:RBI}, and the components along the
motions of the vacua give the second line of Eq.~\eqref{eq:hE}.

The protection comes from a scaling symmetry. The Riccati equation $p_Q^2-i\hbar\,\partial_qp_Q=2u-\cW'^2$ keeps its
form when $q$ and the vacua are stretched by a factor $\lambda$, provided $u\to\lambda^{2N}u$ and
$\hbar\to\lambda^{N+1}\hbar$: in this problem $\hbar$ carries a dimension, like the energy. The quantum periods are
dimensionless, so $\hat s$ lies in the kernel of the two-form, and on the three-dimensional space of $\hbar$, $u$ and
$\cS$ this fixes the form up to a single function. Since the form is closed, that function has the dimension of $\hbar^{-3}$. Order by order in $\hbar$,
the form depends polynomially on $u$ and on the positions of the vacua, all of positive dimension, so a quantum
correction would need a negative dimension. None is possible: only the classical constant survives, and the whole $\hbar$ dependence is fixed by
dimensional analysis. A direct computation confirms this~\cite{TU2}. Every pairing is a sum of residues at the turning points and
at infinity; near a simple turning point every WKB problem is equivalent to the Airy problem~\cite{Aoki:1991,Kawai:2005},
so the quantum corrections there add up to zero, and infinity sees only the classical part.

The argument uses only the scaling, simple turning points, and the absence of a residue of $p\,dq$ at infinity. It
therefore extends to harmonic minima of different depths, where the quantum form is the classical symplectic form of the curve,
extended along $\hbar$ by the same dilation.

\subsection{Discussion}
Three points deserve emphasis. First, the result is constructive and algebraic. The fluctuation
series around every instanton of a multi-well system follows, to any order, from perturbation theory around its vacua.
No multi-loop expansion around a classical solution is needed. Together with the large-order relations of resurgence,
the structure closes on itself: the early terms of perturbation theory fix the instanton data, which in turn govern its
late terms~\cite{Serone:2017nmd}.

Second, the structure is local. Each barrier couples only the two wells it separates, so the exact quantization
condition has the form of a nearest-neighbor chain~\cite{Delabaere:1997,TU2}, with the perturbative ladders as on-site data and the
instanton functions as couplings. This is the tight-binding picture of solids and lattices~\cite{Fefferman:2025pnas,Johnstone:2025},
and the one in which tunneling splittings of molecules with several
equivalent minima are interpreted~\cite{Richardson:2016,Zhu:2023water}, usually with couplings computed at leading order; in one
dimension the present construction supplies every coupling to all orders. 
It would be interesting to extend these ideas to multi-dimensional tunneling systems, building on the leading-order Bender-Wu analysis for tunneling in multi-dimensional systems in \cite{Bender:2001ap}.

Third, the symplectic geometry of the curve is not deformed by quantization, although every period is. With $y=ip$ the
curve reads $y^2=\cW'(q)^2-2u$. This is the Seiberg--Witten curve of pure $SU(N)$ gauge theory, with the vacua as Coulomb
moduli~\cite{Seiberg:1994rs,Klemm:1994qs,Argyres:1994xh}, and a spectral curve of matrix-model type~\cite{Cachazo:2001jy,Dijkgraaf:2002fc,Chekhov:2002tf}. There, Lagrangian slices of the
classical periods define the prepotential, and their quantum counterpart is the Nekrasov--Shatashvili free
energy~\cite{Nekrasov:2009rc,Mironov:2009uv,Aganagic:2011mi,Grassi:2019}. Our result gives the full two-form, with $\hbar$ as a coordinate and along directions that
change $\cW$. A derivation from that side would be valuable.

Our statements hold order by order in $\hbar$. Since Borel
resummation respects products and derivatives, and the Stokes automorphisms preserve the two-form, we expect them to hold
for the resummed periods (on the resurgent structure of quantum periods, see~\cite{Gu:2022}). Multi-well quantum mechanics is the simplest setting with
several species of instantons and bions, the semiclassical building blocks of gauge theories on small
circles~\cite{Unsal:2007jx,Argyres:2012ka,Dunne:2012ae}. Whether a protected symplectic structure of this kind survives there is a question worth
pursuing.

\emph{Acknowledgments.}--- M.\"U. is supported by U.S. Department of Energy, Office of Science, Office of Nuclear Physics under Award Number DE-FG02-03ER41260 and by the Simons Foundation Grant (Simons Collaboration on Confinement and QCD Strings). G.D. is supported by the U.S. Department of Energy, Office of Science, Office of High Energy Physics under Award Number DE-SC0010339.  
This work made use of AI tools Claude Opus 5.5 (Anthropic).

%

\section*{End Matter}
\setcounter{subsection}{0}
\renewcommand{\theHsubsection}{E\Alph{subsection}}
\setcounter{equation}{0}
\renewcommand{\theequation}{E\arabic{equation}}
\renewcommand{\theHequation}{E\arabic{equation}}

\subsection{The full two-form}
The quantum periods map the space of parameters $(\hbar,u,q_1,\dots,q_N)$ into the space
of periods, and pull back its symplectic form. With the interior product
$(\iota_X{\rm vol})(Y,Z)={\rm vol}(X,Y,Z)$ and ${\rm vol}=d\hbar\wedge d u\wedge d\cS$, Eq.~\eqref{eq:compact} reads, in
components,
\begin{equation}
\begin{aligned}
\sum_k d a_k\wedge d a^D_k&=\frac{\cS}{\hbar^3}\,d\hbar\wedge d u-\frac{Nu}{\hbar^3}\,d\hbar\wedge d\cS\\
&\quad+\frac{N+1}{2\hbar^2}\,d u\wedge d\cS .
\end{aligned}
\label{eq:twoform}
\end{equation}
The $(\hbar,u)$ component is Eq.~\eqref{eq:RBI}, and Eq.~\eqref{eq:hE} collects components at fixed $E$.

Equation~\eqref{eq:compact} has a simple geometric content. Its left-hand side is a sum of area elements, one for each
sector $(a_k,a^D_k)$ of the quantum period lattice. Each of them receives quantum corrections, with poles and logarithms
at $u=0$; no single sector is protected, because monodromy around $u=0$ mixes the sectors through the Cartan matrix of
$SU(N)$. Its right-hand side is a volume element of the three-dimensional space $(\hbar,u,\cS)$: for tangent vectors
$X$ and $Y$ it is the volume of the parallelepiped spanned by $X$, $Y$ and $\hat s/2\hbar^3$. The quantum periods
distribute a classical volume element over the sectors of the lattice. The distribution is quantum-corrected; the total
is not.

The protected two-form is canonical. It does not depend on the symplectic basis of cycles. It is also preserved by the
Stokes automorphisms of the resummed periods, Eq.~\eqref{eq:stokes}~\cite{Delabaere:1997,Delabaere:1999}, which are the Kontsevich--Soibelman transformations of
wall-crossing~\cite{Kontsevich:2008fj,Gaiotto:2009hg,Iwaki:2014vad,Kontsevich:2020piu}, so it does not depend on the Stokes chamber either. On the slices of fixed $\cS$
and $\hbar$ the form vanishes. These slices are therefore Lagrangian, as in special geometry~\cite{Seiberg:1994rs,Donagi:1995cf,Freed:1997dp}, and the
barrier periods are the gradient of a quantum free energy, $a^D_k=\partial F/\partial a_k$. It obeys a quantum Matone
relation~\cite{Matone:1995rx,Flume:2004rp}, $\partial_\hbar F|_{a,\cS}=-\cS u/\hbar^3$: the perturbative energy is the $\hbar$-derivative of
the free energy at fixed quantum numbers.

\subsection{The geometric derivation}
The derivation uses three properties of $\sigma=\sum_kda_k\wedge da^D_k$.

\emph{(i) Closed:} $\sigma=d\big(\sum_ka_k\,da^D_k\big)$.

\emph{(ii) Dilation invariant.} The Riccati equation $p_Q^2-i\hbar\,\partial_qp_Q=2u-\cW'^2$ is invariant under
$(q,p_Q)\to(\lambda q,\lambda^Np_Q)$ when the moduli scale as $q_j\to\lambda q_j$, $u\to\lambda^{2N}u$ and
$\hbar\to\lambda^{N+1}\hbar$, so that $\cS\to\lambda^2\cS$. The quantum periods, $\frac1\hbar\oint p_Q\,dq$ up to constants,
are therefore dimensionless, $\hat s\,a_k=\hat s\,a^D_k=0$, and
\begin{equation}
\iota_{\hat s}\,\sigma=\sum_k\big(\hat s(a_k)\,da^D_k-\hat s(a^D_k)\,da_k\big)=0 .
\label{eq:kernel}
\end{equation}

\emph{(iii) Regular.} Order by order in $\hbar$, the coefficients of $\sigma$ are polynomials in $u$ and the $q_j$. They are
single-valued, since monodromy acts on $(a_k,a^D_k)$ by symplectic matrices; they are finite, since near a vanishing
cycle $a^D\sim a\log a$ and the logarithm multiplies $da\wedge da=0$; and they grow at most polynomially. This is where
the absence of a residue of $p\,dq$ at infinity enters: such a residue, divided by $\hbar$, would be a further
variable of weight zero.

\emph{The form on $(\hbar,u,\cS)$.} In three dimensions every two-form is $\iota_X{\rm vol}$ for a vector field $X$, and
by~\eqref{eq:kernel} ${\rm vol}(X,\hat s,\cdot\,)=0$, so $X$ is parallel to $\hat s$: $\sigma=\varphi\,\iota_{\hat s}{\rm vol}$ with
a single function $\varphi(\hbar,u,\cS)$. Since $\hat s$ has divergence $3(N+1)$, closedness gives
\begin{equation}
d\sigma=\mathcal L_{\varphi\hat s}{\rm vol}=\big[\hat s(\varphi)+3(N+1)\varphi\big]\,{\rm vol}=0 ,
\end{equation}
so $\varphi$ has the weight of $\hbar^{-3}$. Hence $\varphi=\hbar^{-3}\sum_{m\ge0}\hbar^m\varphi_m(u,\cS)$, where the
series starts at $m=0$ because $\sigma\sim\hbar^{-2}$ classically, and $\varphi_m$ has weight $-m(N+1)$ under
$\hat s_0=2Nu\,\partial_u+2\cS\,\partial_\cS$. By (iii) the $\varphi_m$ are polynomials in variables of positive weight. A
polynomial of negative weight vanishes, and one of weight zero is a constant, so $\varphi=\kappa/\hbar^3$. The classical Riemann
bilinear relation, $\sigma_{\rm cl}=\frac{N+1}2du\wedge d\cS$, gives $\kappa=\frac12$: this is Eq.~\eqref{eq:compact}.

\emph{Shape directions.} For $N\ge3$ the vacua also move at fixed $\cS$, and the same weights settle these directions.
Since $\hat s$ has an $\hbar$ component, Eq.~\eqref{eq:kernel} fixes $\sigma$ from its restriction to the slices of fixed
$\hbar$. There $\sigma=\hbar^{-2}\sum_{\ell\ge0}\hbar^{2\ell}\sigma_\ell$, where $\sigma_\ell$ is a two-form in $u$ and the $q_j$
with polynomial coefficients and weight $2(1-\ell)(N+1)$. A nonzero polynomial two-form has weight at least $2$, since $du$
and $dq_j$ carry weights $2N$ and $1$. So all quantum corrections $\sigma_{\ell\ge1}$ vanish, and $\sigma$ is fixed by
$\sigma_0=\sigma_{\rm cl}$, a residue at infinity that depends on the vacua only through $\cS$.

\subsection{One double-well relation per barrier}
On the slice of fixed $\cS$, with $u=\hbar E$, Eq.~\eqref{eq:twoform} reduces to
$\sum_kda_k\wedge da^D_k=(\cS/\hbar^2)\,d\hbar\wedge dE$. Where the $a_k$ are good coordinates on the energy and the
shape, the quantum free energy above, $dF=\sum_ka^D_k\,da_k-\cS E\,d\hbar/\hbar^2$, is a function of $(\hbar,a)$, and the
equality of its mixed derivatives is $\partial E/\partial a_k=-(\hbar^2/\cS)\,\partial_\hbar a^D_k|_a$, one relation
per barrier. At fixed $a$ the Gamma functions of~\eqref{eq:weber} are constants and $\hbar^{-B_j}$ gives
$(B_k+B_{k+1})/\hbar$. The classical logarithms move with the vacua and are kept with the fluctuation function,
\begin{equation}
\begin{gathered}
\mathcal A_k=A_k-\sum_{j=1}^NL_{kj}B_j,\\
L_{kj}=\begin{cases}\log(2\omega_j\Delta_k^2), & j=k,k+1,\\[2pt]
2(-1)^{j-k}\log\Big|\dfrac{q_{k+1}-q_j}{q_k-q_j}\Big|, & \text{otherwise},\end{cases}
\end{gathered}
\label{eq:cA}
\end{equation}
which gives Eq.~\eqref{eq:DUbarrier}. With two vacua held fixed instead of $\cS$, terms in $\partial\cS/\partial a_k$
appear and hide this form.

\subsection{Weber factors and cross-ratios for every $N$}
At small $u$ every factor in Eq.~\eqref{eq:weber} can be derived by hand. Across the barrier, between the turning points $q_k^+$ and $q_{k+1}^-$,
$\hbar a^D_k=2\int_{q_k^+}^{q_{k+1}^-}\sqrt{\cW'^2-2u}\,dq$, so
$\partial_u(\hbar a^D_k)=-2\int_{q_k^+}^{q_{k+1}^-}dq/\sqrt{\cW'^2-2u}$.
Away from the two vacua the integrand is $1/|\cW'|$, and partial fractions, $1/\cW'=\sum_j1/[\cW''(q_j)(q-q_j)]$, with
the alternating signs of $\cW''(q_j)$, give the logarithms of the distances to all vacua. Near each of the two vacua the
well is harmonic, $\int^{\epsilon}dx/\sqrt{\omega_j^2x^2-2u}=\omega_j^{-1}[\log\epsilon+\frac12\log(2\omega_j^2/u)]$, and
the cutoff $\epsilon$ cancels. Integrating from $u=0$,
\begin{equation}
\begin{aligned}
\hbar a^D_k=S_k&-\sum_{j=k,k+1}\frac u{\omega_j}\Big[\log\frac{2\omega_j^2\Delta_k^2}u+1\Big]\\
&-2\!\!\sum_{j\neq k,k+1}\!\!(-1)^{j-k}\,\frac u{\omega_j}\log\Big|\frac{q_{k+1}-q_j}{q_k-q_j}\Big|+\dots,
\end{aligned}
\label{eq:smallu}
\end{equation}
up to $O(u^2\log u)$. With $B_j=u/\hbar\omega_j$ and Stirling's formula,
$\log\Gamma(\frac12+B)=B\log B-B+\frac12\log2\pi+\dots$, this is Eq.~\eqref{eq:weber} with no $O(u)$ term in $A_k$;
the two factors $\sqrt{2\pi}$ give the $2\pi$. The scale $2\omega_j$ of each harmonic well, the width $\Delta_k$ of the
barrier, and the cross-ratios, residues of $1/\cW'$ at the far vacua with alternating signs, are therefore classical. By
Picard--Lefschetz, $\log u$ multiplies the full actions of the two adjacent wells at every order in $u$; near each of
them the problem at fixed $E$ is Weber's, with the exact $B_j$ as parameter~\cite{Takei:2008}, which completes the Stirling
series to $\Gamma(\frac12+B_j)$.

To all orders in $\hbar$, Eq.~\eqref{eq:weber} follows from an exact identity. On the
complex $q$-plane, the Euclidean momentum $\sqrt{\cW'^2-2u}$ is the electric field of an external potential $\cW$ together
with line charges on the wells, with the WKB momentum as density, $\rho_j=\frac1\pi\sqrt{2u-\cW'^2}$. The charge of well $j$ is
its action, the signs alternate along the chain, and the total charge vanishes, which is the sum rule
$\sum_j(-1)^jB_j=0$. The wells are equipotentials, and the action of a barrier is twice the potential difference between
its two wells:
\begin{equation}
\hbar\,a^D_k=S_k-2\sum_{j=1}^N(-1)^{j-k}\Big\langle\!\Big\langle\ln\Big|\frac{q-q_{k+1}}{q-q_k}\Big|\Big\rangle\!\Big\rangle_j ,
\label{eq:electro}
\end{equation}
where $\langle\!\langle\cdot\rangle\!\rangle_j$ is the average over well $j$ with the even quantum momentum as
density, and $\langle\!\langle1\rangle\!\rangle_j=\hbar B_j$. The identity holds at every energy below the barrier tops
and to all orders in $\hbar$, because the quantum corrections to the momentum decay at infinity. At small $u$ a far well
acts as a point charge, which gives the cross-ratio of~\eqref{eq:weber}, and an adjacent well contributes its
self-energy, which gives the logarithms. The self-energy of a harmonic well is, up to elementary terms, $\ln\Gamma(\frac12+B)$~\cite{Takei:2008}, and
anharmonicity adds only terms regular at $u=0$, with rational coefficients~\cite{Aoki:1991}. Evaluated with the local data at the vacua, Eq.~\eqref{eq:electro}
gives the $A_k$ directly.

\subsection{Minima of different depths}
Write any polynomial potential as $V=\frac12\cW'^2+\delta V$ with $\deg\delta V\le N-1$, and expand
$p=\pm i\sum_rc_rq^{N-r}$ at infinity. If $p\,dq$ has no residue there, $c_{N+1}=0$, then to all orders, on the space of
$\hbar$, $u$ and all coefficients of $V$,
\begin{equation}
\sum_k d a_k\wedge d a^D_k=\frac1{(N+1)\hbar^3}\,\iota_{\hat s}\big(d\hbar\wedge\sigma_{\rm cl}\big),
\label{eq:generic}
\end{equation}
where $\sigma_{\rm cl}=\sum_k d W^{(0)}_{\alpha_k}\wedge d W^{(0)}_{\beta_k}
=-2\sum_{r=0}^N d c_r\wedge d c_{2N+2-r}/(N+1-r)$ is the classical symplectic form, a residue at infinity. For degenerate
vacua $\sigma_{\rm cl}=\frac{N+1}2d u\wedge d\cS$, which is Eq.~\eqref{eq:compact}. The quantum symplectic form is the
classical one, extended along $\hbar$ by the dilation, and minima of different depths are allowed once
$N\ge3$~\cite{TU2}. For generic potentials, P/NP relations along deformations that keep the residues of the WKB
differential fixed were constructed in~\cite{Kaya:2026,Cavusoglu:2026,Gahramanov:2026hld,Gahramanov:2026yby}, and the bilinear pairings
entering them were shown to receive no quantum corrections in~\cite{Kaya:2026,Cavusoglu:2026}, in overlap with
Eq.~\eqref{eq:generic}. Exact-WKB analyses of potentials with non-degenerate minima, including supersymmetric and
quantum-deformed ones, are in~\cite{Misumi:2025,Kamata:2021}.
The residue itself, the top coefficient of $\delta V$, is excluded. At genus one it is known to obstruct the double-well form of the
relation~\cite{Cavusoglu:2023bai,Cavusoglu:2024usn}; including it as a further coordinate is a natural extension.

\end{document}